\pdfoutput=1
\documentclass[largeformat]{interact}

\usepackage{epstopdf}
\usepackage[caption=false]{subfig}
\usepackage[natbibapa,nodoi]{apacite}
\renewcommand\bibliographytypesize{\fontsize{10}{12}\selectfont}

\usepackage{multirow}
\usepackage{tabularx}
\usepackage{array}
\usepackage{placeins}
\usepackage{xurl}
\usepackage{orcidlink}
\hypersetup{hidelinks}
\graphicspath{{figures/}}

\newcommand{\unitree}{Unitree G1}

\begin{document}

\title{What Makes a Humanoid Robot a Coach? Understanding Novices' Experiences and Expectations in Resistance Training}

\author{
\name{Jiyao~Wang\textsuperscript{a}\,\orcidlink{0000-0002-0743-0121},
Haozhe~Li\textsuperscript{b}, Haoyu~Ruan\textsuperscript{c},
Zhijie~Yi\textsuperscript{d}, Jinghao~Huang\textsuperscript{e},
Yanying~Zhu\textsuperscript{e},
Dengbo~He\textsuperscript{d,$\ast$}\,\orcidlink{0000-0003-4359-4083} and
Jiangbo~Yu\textsuperscript{a,$\ast$}\,\orcidlink{0000-0002-4525-4640}\thanks{$^{\ast}$Corresponding
authors. Email: dengbohe@hkust-gz.edu.cn (D. He); jiangbo.yu@mcgill.ca (J. Yu)}}
\affil{\textsuperscript{a}Department of Civil Engineering, McGill University,
Montreal, Quebec, Canada; \textsuperscript{b}Department of Electrical and
Computer Engineering, University of Toronto, Toronto, Ontario, Canada;
\textsuperscript{c}Artificial Intelligence Thrust, The Hong Kong University
of Science and Technology (Guangzhou), Guangzhou, China; \textsuperscript{d}Intelligent Transportation
Thrust, The Hong Kong University of Science and Technology (Guangzhou),
Guangzhou, China; \textsuperscript{e}Robotics and Autonomous Systems Thrust,
The Hong Kong University of Science and Technology (Guangzhou), Guangzhou,
Guangdong, China}
}

\maketitle

\begin{abstract}
For novices lifting weights, coaching involves both learning how to move and
judging whether to continue. Humanoid robots could use their hands to show how
far to move and physiological signals to inform advice, yet how novices
interpret and use this guidance as exercise demands change remains unclear.
In a 2$\times$2 Wizard-of-Oz study, a certified trainer teleoperated a
humanoid coach for 48 novices, with contact and access to heart-rate (HR)
information varied between participants. Participants completed four
exercises across two phases; 44 were interviewed. Neither manipulation
produced overall differences in ratings or expert-rated movement quality. With contact,
trust in the robot's judgement varied across exercises and was highest for the
seated shoulder press. Helpfulness declined less across phases with
HR-informed than visual guidance. Interviews showed that hand targets
clarified movement endpoints, while touches on the body could leave the
intended adjustment or target muscle unclear. These findings inform how
humanoid coaches communicate physical corrections and support novices as
exercise demands change.
\end{abstract}


\section{Introduction}

Resistance training contributes to physical health and functional capacity
\citep{garber2011quantity}, but starting a program requires more than choosing
an exercise and lifting a weight. Novices must learn how to position their
body, control the movement, and recognize whether they are performing it
correctly. Personal trainers support this process by selecting exercises,
demonstrating movements, observing execution, and providing corrective cues
\citep{lincoln2023progressive}. However, obtaining individual guidance
throughout training can be difficult. Interviews with women who regularly
perform muscle-strengthening exercise document the cost of personal training
and difficulties scheduling guidance, alongside uncertainty about correct
exercise execution \citep{rosaini2026wish}. These difficulties motivate
technologies that can support people as they develop confidence and technique.

Human--computer interaction (HCI) research has explored several forms of digital exercise assistance.
Conversational agents combine dialogue and wearable data to support
personalized physical-activity planning \citep{jorke2025gptcoach}. Smart
mirrors align a virtual trainer with the user's reflection and provide
real-time posture correction \citep{park2021smartmirror}, while mixed-reality
mirrors combine visual instructions with a view of the user's own movement
\citep{zhou2022mirror}. Avatar coaches have also provided motion-based visual
and audio feedback during dumbbell exercise \citep{mathur2026augmentedathlete}.
However, presenting a cue does not ensure that a person can readily follow
it while exercising. For example, the benefits of mixed-reality mirror
guidance diminished for movements involving larger changes in body position
and viewing perspective \citep{zhou2022mirror}. Guidance therefore needs to
account for both the information a learner needs and how they can attend to
that information during movement.

\begin{figure}[t]
  \centering
  \includegraphics[width=\textwidth]{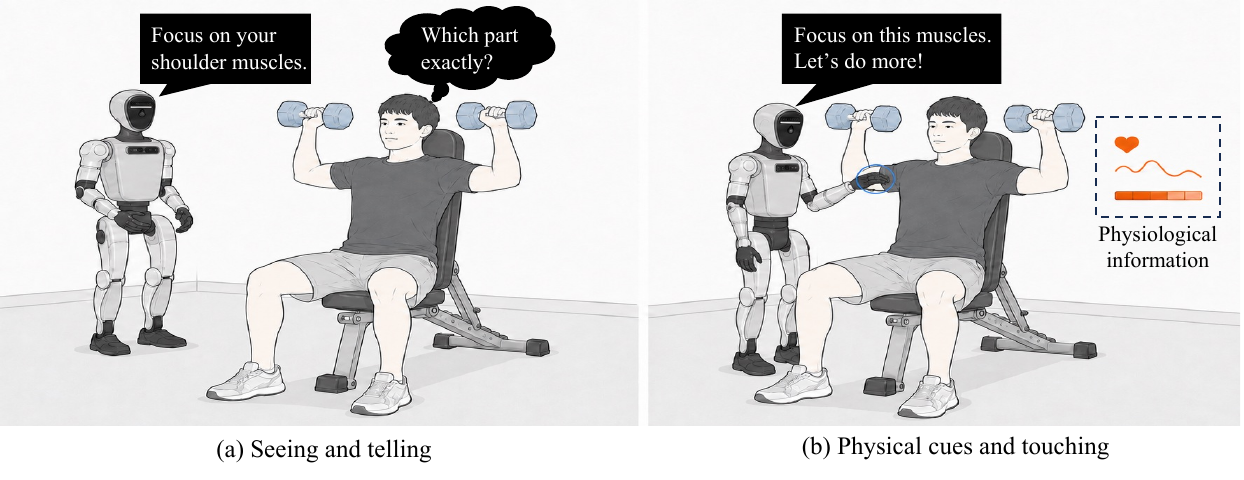}
  \caption{Physical cues during humanoid coaching: (a) speech and
  demonstration can leave the intended muscle or movement unclear to a
  novice; (b) a brief touch identifies the body region concerned.
  Physiological information can also inform the robot's coaching. Contact and physiology were varied independently in the study.}
  \label{fig:teaser}
\end{figure}

Recent advances in robot technology create further
opportunities to investigate humanoid robots as exercise coaches.
A humanoid can demonstrate an action
in the trainee's physical space and place its hand near the body or intended
movement endpoint. A brief touch could identify where a correction is needed,
while a reachable hand could indicate how far to move (Figure~\ref{fig:teaser}).
Human--robot interaction (HRI) research has already investigated robots that
demonstrate and monitor exercises \citep{fasola2013exercise}, support home
training \citep{salomons2022colocated}, and adapt feedback styles during
dumbbell exercise using heart-rate-related fatigue information
\citep{kaushik2025feedbackstyle}. Other work combines robot coaching with
vibrotactile feedback from a vest \citep{mois2025haptic}, or uses robot
position, pose, and hand-contact cues to guide physical tasks
\citep{mohan2024feedback}. Together, these studies establish several ways
robots can support exercise and communicate through their bodies.

Research on social robots further shows that the purpose of physical contact
and how it is communicated shape users' responses. In a nursing study, the
same wiping motion was received more favorably when described as cleaning
than comforting \citep{chen2014touch}. A recent video study also linked clearer
information before contact to greater perceived safety \citep{zhao2026pretouch}.
However, resistance-training novices must also translate a robot's contact
into a movement adjustment while controlling a weight. Exercises vary in how directly trainees can see their working limb and
how much they must stabilize their trunk \citep{lincoln2023progressive,saeterbakken2012core}. How novices
understand and use physical guidance across these movement demands remains
unclear. Examining their experience alongside movement quality can clarify
how a humanoid's guidance supports novices across exercises with different
visibility and trunk constraint.

Coaching needs may also change as a novice progresses from learning a
trajectory to completing a heavier set: a positional reference can help
explain a movement, while increasing effort raises questions about whether
and how to continue. Physiological information such as heart rate (HR) could
help a humanoid coach respond, although its interpretation depends on the
person and exercise \citep{achten2003heartrate,rutjes2022data}. Yet how novices
experience HR-informed guidance across training phases, and what they expect
the robot to explain, remain unclear. Its reception may also depend on how corrections
and encouragement are expressed. Evaluation concerns can discourage
participation in weight training \citep{salvatore2010gym}, making novices'
expectations of the robot's social interaction relevant alongside its
physical and physiological guidance.

Using an experiment followed by semi-structured interviews, we address three
research questions:
\begin{itemize}
  \item \textbf{RQ1:} How do physical contact and HR-informed guidance from a
  humanoid coach relate to novices' experience and movement quality across
  exercises and training phases?
  \item \textbf{RQ2:} How do novices understand and use the robot's physical
  guidance, and what difficulties do they encounter while exercising?
  \item \textbf{RQ3:} What do novices expect from the robot's training advice
  and social interaction as a coach?
\end{itemize}

We conducted a 2$\times$2 between-participant study with 48 resistance-training
novices, varying Contact or No Contact and Physiology Guidance or Visual
Guidance. We used Wizard of Oz (WoZ) so that participants experienced the
humanoid as an autonomous coach \citep{riek2012woz}: a certified trainer teleoperated a \unitree{} and supplied
coaching decisions using visual observation and, when available, HR.
Participants were informed of this involvement only after completing all
study activities.
Participants completed four dumbbell exercises with different movement
visibility and trunk constraint, each with a Technique episode followed by
a heavier Challenge episode. We collected 384 immediate experience reports,
384 expert movement-quality ratings, and 44 interviews.

These data provide empirical design insights for humanoid robot coaches. Neither contact nor access to HR information produced
overall differences in ratings or expert-rated movement quality.
 With contact, trust in the
robot's judgement varied across the four exercises and was highest for the
seated shoulder press.
Helpfulness declined less from Technique to Challenge under Physiology
Guidance than Visual Guidance. Interviews showed how novices used the robot's
body as a source of instruction: a reachable hand clarified where a movement
should end, while a touch could leave the intended adjustment or target
muscle unclear. Together, the findings inform how humanoid coaches make
physical guidance understandable across different exercises and respond to
changing training demands.

\section{Related Work}
\label{sec:related-work}

\subsection{Robot Exercise Coaching}

Exercise robots commonly demonstrate movements, monitor performance, and
encourage people to continue. \citet{fasola2013exercise} combined gesture, speech,
and monitoring in a coach that older adults evaluated more favorably than a
screen-based version. Humanoids have also provided camera-based exercise feedback \citep{aviozsarig2021training} and helped users
sustain exercise longer than when exercising alone
\citep{schneider2016companion}. In a 14-day home deployment, \citet{salomons2022colocated}
found fewer exercise errors with a robot than with a tablet presenting the
same coach; the exercise program included optional dumbbells.
\citet{kaushik2025feedbackstyle} compared firm, encouraging, and
adaptive feedback from Quori during curls and lateral raises, with optional
dumbbells; participants' preferred style did not necessarily yield their best
performance. \citet{mois2025haptic} combined
Pepper's feedback with a haptic vest during squats, finding positive
evaluations but no significant difference in movement correction across
feedback modes. These studies motivate examining both
movement quality and the experience of guidance. We focus on novices
receiving direct physical guidance from a humanoid during loaded exercises.

Physical feedback can make the requested action easier to interpret.
\citet{mohan2024feedback} examined robot position, pose, and hand-contact cues in short physical
tasks, distinguishing ease of understanding from ease of performance and
discussing spatial and attentional demands.
The dynamic-contact exercise games of \citet{fitter2020baxter} likewise required participants
to adjust their position and coordinate with robot hand targets. Other work has
studied physical coordination in partner dance \citep{chen2017dance} and a moving robot as a
running-pace reference \citep{du2026snoopie}. These studies show several ways
that a robot can provide information through its body. Our setting places a
hand-contact reference within a separate, loaded exercise, allowing us to
examine the relationship between understanding the reference and completing
the surrounding movement.

Teleoperation supports studying this interaction while a human supplies the
judgement needed to select and time instructions. Human coaches have operated
robots in longitudinal interventions \citep{bodala2021teleoperated}, and
exercise professionals have identified motion-capture teleoperation as a way
to customize guidance \citep{mohan2024expert}. Such approaches allow an expert
to supply decisions envisaged for an autonomous robot coach. Following WoZ
reporting guidance \citep{riek2012woz,yang2026woz}, we use concealed expert
control to investigate novices' interactions with a humanoid providing
physical and physiology-informed guidance.

\subsection{Physical Guidance in Robot Coaching}

An instruction often relies on additional cues to identify its target.
\citet{jia2026naturally} studied people instructing a robot in virtual household tasks:
speech frequently left target position unclear, while gaze and pointing
provided complementary information. In exercise,
the person follows the robot's instruction, and the target may be a location
for the moving limb or a body region to engage. Augmented feedback can supply
information unavailable through the learner's own perception
\citep{sigrist2013feedback}. Studies of physiotherapy and sports instruction
likewise show professionals combining touch, talk, and demonstration to
identify body parts and guide movement
\citep{keel2023touch,evans2016corrective,ryou2025pedagogical,krol2024touch}.

Robot touch must have an understandable purpose. Participants responded
differently to the same wiping motion when it was described as cleaning or
comforting \citep{chen2014touch}. Responses also depend on touch direction,
body site, and how contact is initiated
\citep{arnold2018touch,zhou2021tactile,paterson2023inviting}; pre-touch cues
improved perceived transparency in a video study \citep{zhao2026pretouch}.
For movement instruction, these findings raise a practical question: can
the trainee recognize what the touch asks them to do while continuing the
exercise?

The surrounding robot body is also relevant. Proxemics studies examine how
people position themselves near robots \citep{mumm2011proxemics,leichtmann2020distance},
and robot movement can affect anxiety without contact
\citep{kulic2007physiological}. Reviews identify motion, proximity, and size
as factors in perceived safety \citep{rubagotti2022safety,akalin2022safety}.
These findings motivate examining how trainees respond to a robot that
demonstrates and gives physical guidance near them. During a resistance
exercise, they must be able to follow its instruction while maintaining their
posture and controlling the weight. Our interviews examine both how novices
use the guidance and what they find difficult about the robot's movements.

\subsection{Physiological Information and Coaching Expectations}

Physiological computing uses physiological signals to inform system responses
\citep{fairclough2009physiological}, with distinct challenges in sensing,
interpretation, and adaptation \citep{schultz2023biosignals}. In exercise HRI,
\citet{kothig2021physio} used HR and heart-rate-reserve zones to inform robot coaching.
These zones describe cardiovascular intensity;
resistance-exercise intensity is characterized separately through lifted load
\citep{garber2011quantity}. \citet{sardinha2024realtime} combined cardiac and movement
information to generate cues such as slowing, breathing, and stopping for
older adults. \citet{kaushik2025feedbackstyle} used HR as fatigue
context when selecting feedback styles.
Physical training robots have also used muscle-activation feedback to adapt
resistance during biceps curls \citep{li2024robocoach}. HR provides relevant but partial
information, as factors beyond physical exertion also influence it
\citep{achten2003heartrate}.

Research on human coaching explains how this information becomes useful.
Coaches combine tracked data with conversation and professional judgement
\citep{rutjes2019beyond,rutjes2022data}; people managing training load similarly
combine tracker readings with how their bodies feel
\citep{karahanoglu2024score}. Conversational coaches have begun to incorporate
wearable data and personal context \citep{jorke2025gptcoach}, with users valuing
advice that addresses their situation \citep{loerakker2025give}. Combining
information from the user with explanations from a robot coach has also
improved perceived usefulness and acceptance \citep{aharony2025transparency}.
These findings motivate examining how novices experience physiology-informed
robot coaching and what training decisions they expect such information to
support. Our study investigates these questions to inform how humanoid
coaches communicate advice about the trainee's physical condition.

Expectations of coaching also involve the experience of receiving correction.
Concerns about evaluation can discourage participation in weight training
\citep{salvatore2010gym}, and a robot's gender cues can shape how people
interpret it \citep{perugia2023gendering}. We examine how novices describe
these interpersonal qualities alongside the robot's physical guidance and
use of physiological information, identifying which aspects of a human coach they
want the humanoid to reproduce.

\section{Methodology}
\label{sec:method}

We combined a controlled experiment with semi-structured interviews to
examine how novices followed humanoid guidance while exercising. Repeated
questionnaires and expert ratings captured their experience and movement
quality; interviews examined how contact, robot movement, and physiological
information shaped their understanding of the coaching.

\subsection{Participants}

We recruited 48 adults new to structured resistance training (27 males, 21
females), aged 18--33 years ($M=23.90$, $SD=3.69$). Eligibility required being at
least 18, passing five exercise-risk screening questions, and reporting no
weekly structured resistance training during the previous six months.
Twenty-eight had never worked with a personal trainer; 20 had done so
occasionally. Each session lasted approximately one hour, with compensation
of 60 CNY.

Stratified balanced allocation distributed gender and prior personal-training
experience across four conditions (12 participants each). Within each
condition, three participants were assigned to each Latin-square exercise
order. Each participant completed eight exercise episodes, yielding 384
episode-level observations for the repeated-measures analyses. The protocol
was approved by the Human and
Artefacts Research Ethics Committee at The Hong Kong University of Science
and Technology (Guangzhou) (protocol: HKUST(GZ)-HSP-2025-0395).

\subsection{Experimental Design and Procedure}
\label{sec:design}

\begin{figure}[t]
  \centering
  \includegraphics[width=\textwidth]{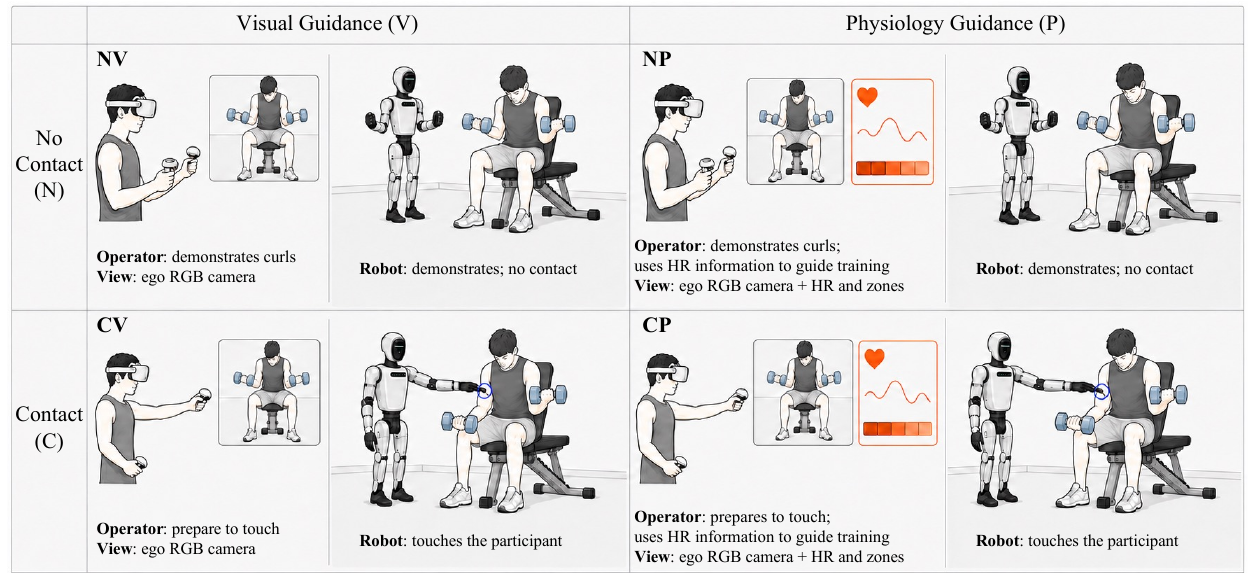}
  \caption{The four coaching conditions. Rows vary Contact (N/C), and columns
  vary Guidance Basis (V/P). The trainer observes egocentric RGB video in all
  conditions and additionally receives HR and individualized
  zones in Physiology Guidance. Demonstration and speech are available
  throughout; contact is enabled only in CV and CP.}
  \label{fig:conditions}
\end{figure}

The 2$\times$2 between-participant design crossed \textit{Contact} (Contact
vs. No Contact) with \textit{Guidance Basis} (Physiology Guidance vs. Visual
Guidance). A certified fitness trainer teleoperated the same humanoid in all
sessions. The protocol controlled access to contact and physiological
information; the trainer selected instructions within these boundaries.
Figure~\ref{fig:conditions} illustrates the four conditions.

\subsubsection{Coaching Conditions}

\textbf{Contact-enabled coaching.} In Contact conditions, the trainer could
use four forms of physical guidance: (1) a reachable endpoint, such as a hand indicating
the requested range of a reverse fly; (2) a brief touch to a target or
compensating muscle region; (3) adjustment of position or posture; and (4)
brief arm support when a participant struggled to complete a movement. The
trainer chose the timing and location according to the exercise and visible
performance, avoided intimate body areas, and introduced contact with a short
verbal cue, such as \emph{I want to check where your muscles are working; just
keep going}. The number and type of touches could therefore vary with the
trainee's needs. In No Contact, the trainer retained demonstration,
speech, visual observation, and exercise management but did not intentionally
initiate robot--participant contact.

\textbf{Physiology Guidance.} All participants wore an ECG chest strap. In
Physiology Guidance, the trainer could view HR and individualized
zones alongside the video and use this information to guide training.
Visual Guidance served as the comparison condition, with the same visual
observation but no access to the physiological display.
The display was
trainer-facing and available during both training phases. Individualized
zone boundaries followed the heart-rate-reserve method
\citep{karvonen1957training,garber2011quantity}:
\begin{equation}
  HR_{\mathrm{boundary}}(q)=HR_{\mathrm{rest}}+
  q\left(HR_{\mathrm{max}}-HR_{\mathrm{rest}}\right),
  \label{eq:hrr-zone}
\end{equation}
where $HR_{\mathrm{rest}}$ is the participant's resting HR,
$HR_{\mathrm{max}}$ is the maximal-heart-rate reference, and $q$ is the
fraction of heart-rate reserve defining a zone boundary. Heart-rate-reserve
zones have also informed robot exercise coaching \citep{kothig2021physio}.
Maximal HR was estimated as
$208-0.7\times\mathrm{age}$ (years) \citep{tanaka2001age}. Before exercise,
participants rested quietly while seated for at least 5 min; resting HR was
the mean of chest-strap HR readings over the following 60 s \citep{sammito2024guideline}.
Zone boundaries used
$q=.30$, $.40$, $.60$, and $.90$, corresponding to very light, light,
moderate, vigorous, and near-maximal cardiovascular intensity
\citep{garber2011quantity}. These categories described the cardiovascular
display and did not prescribe dumbbell loads.

The trainer interpreted this cardiovascular information alongside visible
movement and used professional judgement to choose instructions and
adjustments.

\subsubsection{Movement Visibility, Trunk Constraint, and Training Phases}
\label{sec:contexts}

\begin{figure}[t]
  \centering
  \includegraphics[width=\textwidth]{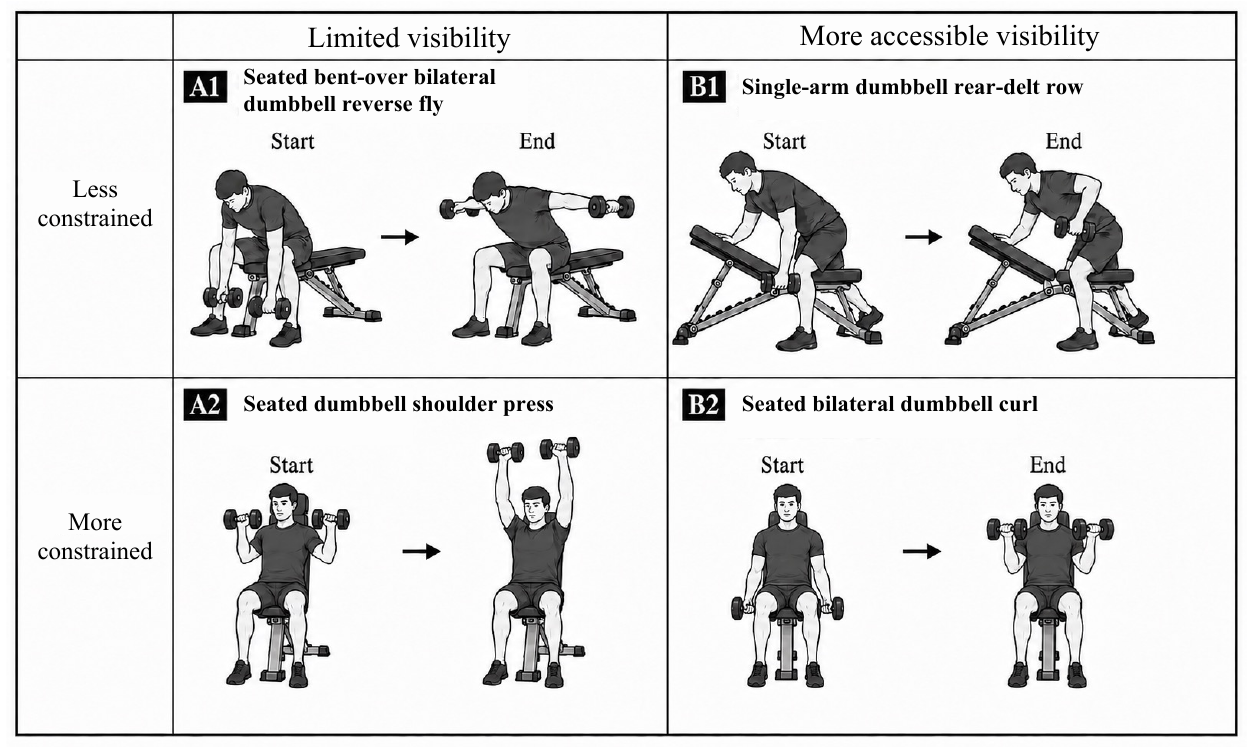}
  \caption{The four exercise contexts, showing start and end postures: A1,
  seated bent-over bilateral dumbbell reverse fly; A2, seated dumbbell
  shoulder press; B1, single-arm dumbbell rear-delt row; and B2, seated
  bilateral dumbbell curl. A/B indicate limited/more accessible movement
  visibility; 1/2 indicate less/more constrained trunk motion.}
  \label{fig:exercise-contexts}
\end{figure}

Participants completed four dumbbell exercises selected to vary
\textit{Movement Visibility} (Limited vs. More Accessible) and
\textit{Trunk Constraint} (Less Constrained vs. More Constrained;
Figure~\ref{fig:exercise-contexts}). These were analyzed as separate
within-participant factors. Movement Visibility describes how directly the
trainee can see the working limb and its trajectory. Visual and haptic feedback supply different information for
movement correction \citep{goodman2018amending,sigrist2013feedback}. The A
exercises offered a limited direct view; the B exercises made the working arm
and path more accessible. Trunk Constraint describes how much the exercise
setup limits trunk motion. The exercises labeled 1 left the trunk freer to
move; those labeled 2 constrained it through the bench and seated setup.
This distinction concerns the trunk movements a novice must coordinate
during a lift, consistent with evidence that posture and exercise
configuration alter core-muscle demands and attainable load
\citep{saeterbakken2012core,saeterbakken2013body}. Each participant completed
two exercises at each visibility level and two at each constraint level.

Each exercise contained a Technique episode followed by a Challenge episode.
Before the formal session, the trainer set each participant's dumbbell
loads based on their physical condition, professional judgement, and trial
lifts. During Technique, the trainer used a light individual load and taught the
trajectory and intended muscle engagement through 10
repetitions with corrective feedback. Challenge comprised 10
repetitions at a heavier individual load, avoiding maximal exertion. The
trainer continued corrections while emphasizing encouragement and, where
permitted, brief support. Participants rested approximately three minutes
between sets, and each set ended after the planned repetitions. Exercise
order followed a cyclic Latin square, but Technique always preceded Challenge
to preserve the training progression.

\subsubsection{Procedure}
\label{sec:procedure}

All participants completed the screening and background questionnaire
before training. After screening and consent, a researcher introduced the
procedure, bench, dumbbells, and humanoid coach in a closed laboratory room. The researcher
fitted the chest strap and obtained resting HR for the individualized
zones. Participants then completed the four exercises in their assigned
order, with a safety researcher monitoring from the entrance; no emergency
stop or adverse event occurred in the analyzed sessions. Actual
execution order was recorded. After each of the eight episodes, participants
completed a short questionnaire; all 48 completed a post-session
questionnaire after the final episode.

Forty-four participants also completed an interview of approximately 10
minutes: all 24 in the Contact conditions and 10 in each No Contact
condition. Another researcher involved in
the experiment conducted the interviews in the room. Questions covered
memorable events, the robot's role, contact and near-body guidance, intervention timing,
control, exercise and phase differences, and comparisons with human and
virtual coaches. Condition-specific follow-up probes examined contact or physiological
guidance when these were available to the participant. The common interview outline is provided in
Appendix~\ref{app:interviewguide}.

\subsection{Apparatus and Wizard-of-Oz Implementation}
\label{sec:apparatus}

\begin{figure}[t]
  \centering
  \includegraphics[width=0.9\textwidth]{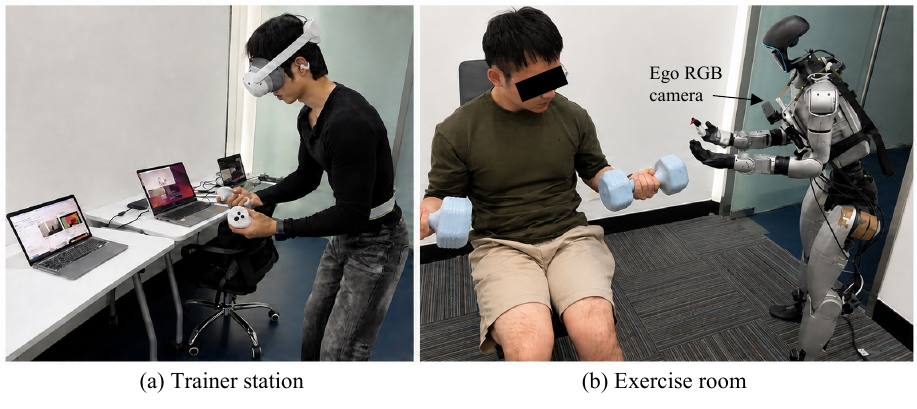}
  \caption{Experimental apparatus: (a) the trainer station with headset,
  controllers, and computers; (b) the exercise room, showing a participant,
  the Unitree G1, and its egocentric RGB camera.}
  \label{fig:apparatus}
\end{figure}

The trainer controlled a \unitree{} using a PICO head-mounted display, two
hand controllers, and three trackers at the waist and feet
(Figure~\ref{fig:apparatus}). An Ubuntu laptop ran TWIST2
\citep{ze2025twist2}, with tracking data transmitted by XRoboToolkit
\citep{zhao2025xrobotoolkit}. The robot's egocentric RGB camera returned the
participant view to the trainer, who controlled the robot's motion and
delivered its speech live. This WoZ arrangement
allowed the trainer to supply the visual interpretation, physiological
interpretation, and coaching decisions envisaged for an autonomous humanoid. The assigned condition
determined whether the trainer could use contact and view HR information.
Participants were told that the humanoid was a robot coach that would guide
their training autonomously. They were not informed of the
trainer's involvement during training, questionnaires, or interviews.
Teleoperation was disclosed after they had completed all study activities.

A WISEWOW chest strap transmitted raw 16-bit ECG samples over Bluetooth at
500 Hz to a custom Android program. The program detected R peaks, rejected
implausible RR intervals, and smoothed heart-rate estimates for the current
value and zone display. The signal-processing parameters are reported in
Appendix~\ref{sec:ecg-processing}. The trainer received this display only in
Physiology Guidance. Two RGB cameras recorded the robot and participant from
different views for subsequent movement assessment.

\subsection{Measures}
\label{sec:measures}

We assessed three aspects of the coaching experience---Comfort,
Helpfulness, and Judgement Trust---and expert-rated Movement Quality to
relate participants' evaluations to their execution.

\textbf{Background characteristics.} Registration collected demographics,
screening information, previous personal-training and robot experience, and
an adapted 14-item Negative Attitudes toward Robots Scale (NARS)
\citep{nomura2006nars}, an adapted 11-item Social Touch Questionnaire
\citep{wilhelm2001touch}, and a six-item trust-propensity measure adapted
from \citet{merritt2008trust}. We retained \textit{Coaching Experience},
\textit{Robot Experience}, the three NARS subscales, \textit{Touch Aversion},
and \textit{Trust Propensity} as background characteristics; higher NARS
scores indicate more negative attitudes. Internal consistency was
$\alpha=.796$, $.682$, and $.847$ for the three NARS subscales, $.879$ for Touch
Aversion, and $.807$ for Trust Propensity.

\textbf{Episode experience.} After each episode, three study-specific
five-point items assessed \textit{Comfort} (comfort and acceptability of the
guidance), \textit{Helpfulness} (perceived support for performing the
movement), and \textit{Judgement Trust} (trust in the robot's assessment of
the current movement). These constructs address concerns examined in work
on comfort in HRI \citep{akalin2022safety}, robot feedback for physical tasks
\citep{mohan2024feedback}, and experience-based trust in automation
\citep{merritt2008trust}, respectively. The post-session questionnaire also included
validated scales of trust in automation \citep{jian2000trust} and perceived
intelligence \citep{bartneck2009godspeed}, reported in Appendix~\ref{app:post}.

\textbf{Movement Quality.} Following
video-based functional movement assessment \citep{xing2022functional},
two other licensed fitness coaches assessed synchronized
dual-view recordings with audio without being told the assigned conditions.
Their shared five-point rubric covered movement structure, body and joint
position, effective range of motion, trajectory and control, alignment of
resistance with the intended movement, and visible compensation. Scores
ranged from 1 (\emph{Poor}) to 5 (\emph{Excellent}); the complete rubric is
available at \url{https://github.com/WJULYW/humanoid-robot-coach-data}.
The two coaches first scored the episodes independently. A two-way mixed,
single-measure, absolute-agreement intraclass correlation coefficient (ICC)
was 0.91 (95\% CI [0.88, 0.94], $p<.0001$), indicating high inter-rater
reliability. The coaches then discussed disagreements and reached consensus
on one final integer score per episode for analysis.
Table~\ref{tab:variables} summarizes the analyzed variables.

\begin{table}[!htbp]
  \caption{Variables used in the quantitative analyses.}
  \label{tab:variables}
  \centering
  \footnotesize
  \renewcommand{\arraystretch}{1.08}
  \setlength{\tabcolsep}{2pt}
  \begin{tabularx}{\textwidth}{@{}>{\raggedright\arraybackslash}p{0.11\textwidth}p{0.21\textwidth}>{\raggedright\arraybackslash}p{0.27\textwidth}X@{}}
    \toprule
    \textbf{Layer} & \textbf{Variable [range]} & \textbf{Distribution} &
    \textbf{Definition} \\
    \midrule
    \multirow{5}{=}{Study Design}
      & Contact [-] & No Contact ($n=24$); Contact ($n=24$)
      & Availability of robot--participant contact for endpoints, muscle cues,
        postural adjustment, and brief support. \\
      & Guidance Basis [-] & Visual ($n=24$); Physiology ($n=24$)
      & Visual observation alone or together with ECG-derived physiological
        information. \\
      & Movement Visibility [-] & Limited ($n=192$); More Accessible ($n=192$)
      & How directly the trainee can see the working limb and its trajectory. \\
      & Trunk Constraint [-] & Less Constrained ($n=192$); More Constrained ($n=192$)
      & Extent to which the exercise setup limits trunk motion. \\
      & Training Phase [-] & Technique ($n=192$); Challenge ($n=192$)
      & Initial technique instruction or the subsequent heavier set. \\
    \midrule
    \multirow{9}{=}{Background}
      & Coaching Experience [-] & No ($n=28$); Yes ($n=20$)
      & Previous experience working with a personal trainer. \\
      & Gender [-] & Female ($n=21$); Male ($n=27$)
      & Self-reported gender. \\
      & Robot Experience [1--5] & Mean: 1.75 (SD: 1.06, min: 1, max: 5)
      & Self-rated prior experience with robots. \\
      & NARS Interaction [1--5] & Mean: 2.13 (SD: 0.72, min: 1, max: 4)
      & Six adapted NARS items on situations and interactions with robots
        \citep{nomura2006nars}. \\
      & NARS Social [1--5] & Mean: 3.16 (SD: 0.71, min: 1, max: 4.80)
      & Five adapted NARS items on the social influence of robots. \\
      & NARS Emotion [1--5] & Mean: 2.90 (SD: 0.86, min: 1, max: 4.67)
      & Three adapted NARS items on emotions in interaction with robots,
        reverse scored. \\
      & Touch Aversion [1--5] & Mean: 3.12 (SD: 0.79, min: 1.36, max: 5)
      & Adapted 11-item Social Touch Questionnaire; higher values indicate
        greater aversion \citep{wilhelm2001touch}. \\
      & Trust Propensity [1--5] & Mean: 3.40 (SD: 0.62, min: 1.83, max: 4.50)
      & Adapted six-item tendency to trust robotic systems
        \citep{merritt2008trust}. \\
    \midrule
    \multirow{3}{=}{Episode Reports}
      & Comfort [1--5] & Mean: 4.27 (SD: 0.66, min: 2, max: 5)
      & Comfort and acceptability during the episode. \\
      & Helpfulness [1--5] & Mean: 4.14 (SD: 0.78, min: 1, max: 5)
      & Helpfulness for performing the current movement. \\
      & Judgement Trust [1--5] & Mean: 3.80 (SD: 0.99, min: 1, max: 5)
      & Trust in the robot's judgement of the current movement state. \\
    \midrule
    Expert Assessment
      & Movement Quality [1--5] & Mean: 2.82 (SD: 0.81, min: 1, max: 5)
      & Consolidated licensed-coach rating of exercise execution. \\
    \bottomrule
  \end{tabularx}
  \vspace{2pt}
  \parbox{\textwidth}{\footnotesize Notes: Experimental-design counts are
  reported at the participant level for between-participant factors and at the
  episode level for within-participant factors. Recorded execution position was
  included only as a nuisance covariate and is not listed as an analytical
  construct. SD: standard deviation.}
\end{table}

\subsection{Quantitative Analysis}
\label{sec:stats}

To quantify the effects of the experimental conditions, we conducted
regression analyses in R 4.3.3 using \texttt{lme4}, \texttt{lmerTest}, and
\texttt{emmeans}. We built a separate linear mixed-effects model for Comfort,
Helpfulness, Judgement Trust, and Movement Quality. Following RQ1, each
model included Contact, Guidance Basis, and their interaction; Movement
Visibility and Trunk Constraint with their interactions with Contact; and
Training Phase with its interaction with Guidance Basis. Coaching
Experience and gender, which were used to stratify condition assignment, and
centered, range-scaled execution position were included as control
variables; the other background characteristics were examined in a robustness
analysis. A participant random intercept and uncorrelated participant
slopes for Movement Visibility and Trunk Constraint accounted for repeated
observations \citep{barr2013random}.

Type III $F$ tests used Satterthwaite degrees of freedom. Within each
outcome, Holm correction \citep{holm1979sequential} was applied separately to
the terms involving Contact and the terms involving Guidance Basis. For
interactions that remained significant, we compared simple effects using
Kenward--Roger degrees of freedom for contrasts and confidence intervals.
Effect sizes are reported as estimated differences and standardized
differences $d$ \citep{westfall2014power}. We considered $p<.05$ statistically
significant. Tables~\ref{tab:statistical-results} and~\ref{tab:selected-posthoc}
report model tests and significant comparisons; Appendix~\ref{app:sensitivity}
reports robustness analyses, including cumulative link mixed models for the
five-point ratings \citep{liddell2018ordinal}.

\subsection{Qualitative Analysis}
\label{sec:qual}

We recorded and automatically transcribed the 44 interviews using Tencent
Meeting. We analyzed the interview texts using hybrid deductive--inductive
thematic analysis \citep{fereday2006hybrid}. Transcripts were recorded
in Mandarin, machine-translated into English, and manually proofread before
analysis.

Three researchers conducted the qualitative analysis. Two researchers
derived coding dimensions from the research questions and interview outline,
including guidance, contact, intervention timing, physiological information,
and comparisons with other coaches. They independently read all
interview texts and coded relevant passages within these dimensions. They
also coded inductively to capture unexpected issues. By comparing their
coding and discussing overlapping codes and interpretations, they
developed a framework of 64 codes across 14 dimensions.

A third researcher reviewed the coding framework and joined the discussion
to refine the interpretation of participants' accounts. The three researchers
compared passages within and across conditions, examining what the robot did,
how participants understood its actions, and what they reported happening
afterward. Together, they organized the codes into three themes: contact
as a movement reference, concerns about robot movement and contact, and
expectations of robot coaching.

During coding, we distinguished reported experiences, hypothetical
preferences, general comparisons, and unclear accounts. We considered both
the assigned condition and what participants described experiencing.
Participant counts indicate how widely a point was reported in the
interviews. We also considered how the interviewer's involvement in the
study and condition-specific questions could shape participants' responses
\citep{tong2007coreq}.

\section{Results}

\subsection{Quantitative Results}
\label{sec:quant-results}

\begin{figure}[!htbp]
\centering
\includegraphics[width=\textwidth]{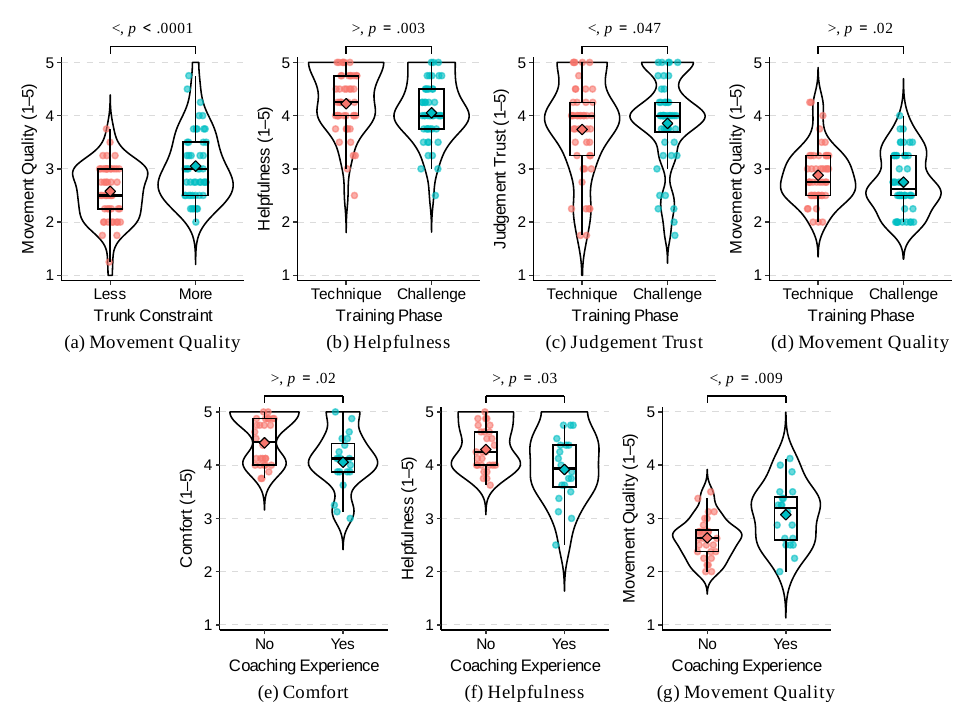}
\caption{Significant categorical main effects: (a) Trunk Constraint on
Movement Quality; (b--d) Training Phase on Helpfulness, Judgement Trust,
and Movement Quality; (e--g) Coaching Experience on Comfort, Helpfulness, and
Movement Quality. Each point is a participant's mean across four episodes
at a factor level in (a--d), or all eight episodes in (e--g). The same 48
participants appear at both levels in (a--d); No/Yes coaching experience
groups contain 28/20 participants. Violins show distributions of participant
means; boxes show medians and interquartile ranges, whiskers extend to
observations within 1.5 interquartile ranges, and diamonds show group means.
Brackets report Type III tests from the mixed models using 384 episode
observations per outcome; $>$/$<$ indicates the direction of the left--right
comparison.}
\label{fig:combined-results}
\end{figure}

Table~\ref{tab:statistical-results} summarizes the four regression models, and
Table~\ref{tab:selected-posthoc} presents the significant comparisons
for discrete predictors. Figure~\ref{fig:combined-results} shows the distributions
for the seven significant main effects, and Table~\ref{tab:exercise} reports
estimates for each exercise.

\begin{table}[!htbp]
\centering
\caption{Summary of statistical results for the four mixed-effects models.}
\label{tab:statistical-results}
\fontsize{8.5}{10.0}\selectfont
\setlength{\tabcolsep}{3pt}
\begin{tabular}{@{}p{.17\textwidth}p{.40\textwidth}p{.22\textwidth}l@{}}
\toprule
\textbf{DV} & \textbf{IV} & \textbf{$F$-value} & \textbf{\textit{p}} \\
\midrule
\multirow{12}{=}{Comfort} & Contact & $F(1, 42)=0.12$ & $.7$ (1) \\
 & Guidance Basis & $F(1, 42)=0.26$ & $.6$ (1) \\
 & Movement Visibility & $F(1, 46)=1.76$ & $.2$ \\
 & Trunk Constraint & $F(1, 46)=0.27$ & $.6$ \\
 & Training Phase & $F(1, 238)=1.15$ & $.3$ \\
 & Coaching Experience & $F(1, 42)=5.96$ & $.02^{**}$ \\
 & Gender & $F(1, 42)=0.15$ & $.7$ \\
 & Execution Position & $F(1, 246)=12.66$ & $.0004^{**}$ \\
 & Contact $\times$ Guidance Basis & $F(1, 42)=0.37$ & $.5$ (1) \\
 & Contact $\times$ Movement Visibility & $F(1, 46)=1.93$ & $.2$ (.7) \\
 & Contact $\times$ Trunk Constraint & $F(1, 46)=0.00$ & $.9$ (1) \\
 & Guidance Basis $\times$ Training Phase & $F(1, 238)=0.01$ & $.9$ (1) \\
\midrule
\multirow{12}{=}{Helpfulness} & Contact & $F(1, 42)=0.65$ & $.4$ (1) \\
 & Guidance Basis & $F(1, 42)=0.91$ & $.3$ (.7) \\
 & Movement Visibility & $F(1, 46)=0.12$ & $.7$ \\
 & Trunk Constraint & $F(1, 46)=0.19$ & $.7$ \\
 & Training Phase & $F(1, 238)=9.18$ & $.003^{**}$ \\
 & Coaching Experience & $F(1, 42)=5.14$ & $.03^{**}$ \\
 & Gender & $F(1, 42)=0.01$ & $.9$ \\
 & Execution Position & $F(1, 219)=8.69$ & $.004^{**}$ \\
 & Contact $\times$ Guidance Basis & $F(1, 42)=0.01$ & $.9$ (1) \\
 & Contact $\times$ Movement Visibility & $F(1, 46)=0.23$ & $.6$ (1) \\
 & Contact $\times$ Trunk Constraint & $F(1, 46)=0.00$ & $1$ (1) \\
 & Guidance Basis $\times$ Training Phase & $F(1, 238)=6.14$ & $.01^{**}$ (.042) \\
\midrule
\multirow{12}{=}{Judgement Trust} & Contact & $F(1, 42)=0.48$ & $.5$ (.5) \\
 & Guidance Basis & $F(1, 42)=0.44$ & $.5$ (.9) \\
 & Movement Visibility & $F(1, 46)=1.82$ & $.2$ \\
 & Trunk Constraint & $F(1, 45)=0.30$ & $.6$ \\
 & Training Phase & $F(1, 237)=3.98$ & $.047^{**}$ \\
 & Coaching Experience & $F(1, 42)=3.87$ & $.056^{*}$ \\
 & Gender & $F(1, 42)=0.00$ & $1$ \\
 & Execution Position & $F(1, 270)=1.21$ & $.3$ \\
 & Contact $\times$ Guidance Basis & $F(1, 42)=1.92$ & $.2$ (.5) \\
 & Contact $\times$ Movement Visibility & $F(1, 46)=3.55$ & $.07^{*}$ (.2) \\
 & Contact $\times$ Trunk Constraint & $F(1, 45)=7.34$ & $.009^{**}$ (.04) \\
 & Guidance Basis $\times$ Training Phase & $F(1, 237)=0.53$ & $.5$ (.9) \\
\midrule
\multirow{12}{=}{Movement Quality} & Contact & $F(1, 42)=1.81$ & $.2$ (.7) \\
 & Guidance Basis & $F(1, 42)=0.23$ & $.6$ (.7) \\
 & Movement Visibility & $F(1, 46)=0.50$ & $.5$ \\
 & Trunk Constraint & $F(1, 43)=39.91$ & $<.0001^{**}$ \\
 & Training Phase & $F(1, 237)=5.63$ & $.02^{**}$ \\
 & Coaching Experience & $F(1, 42)=7.61$ & $.009^{**}$ \\
 & Gender & $F(1, 42)=2.05$ & $.2$ \\
 & Execution Position & $F(1, 271)=3.08$ & $.08^{*}$ \\
 & Contact $\times$ Guidance Basis & $F(1, 42)=0.87$ & $.4$ (.7) \\
 & Contact $\times$ Movement Visibility & $F(1, 46)=0.10$ & $.8$ (.8) \\
 & Contact $\times$ Trunk Constraint & $F(1, 43)=1.69$ & $.2$ (.7) \\
 & Guidance Basis $\times$ Training Phase & $F(1, 237)=3.97$ & $.047^{**}$ (.1) \\
\bottomrule
\end{tabular}
\vspace{2pt}
\parbox{\textwidth}{\footnotesize Notes: Holm-adjusted $p$ values are in
parentheses. $^{*}$ marks $.05\leq p<.10$; $^{**}$ marks $p<.05$.
Tests use Type III sums of squares and Satterthwaite degrees of freedom.}
\end{table}

The exercise conditions were associated with both participants' movement
and their experience of the guidance. Across the four selected exercises,
Movement Quality was 0.48 points higher in More Constrained than Less
Constrained exercises (95\% CI [0.32, 0.63], $d=0.64$, $p<.0001$;
Figure~\ref{fig:combined-results}a). Participants also performed better during
Technique than Challenge, with Movement Quality scores 0.13 points higher
(95\% CI [0.02, 0.24], $d=0.18$, $p=.02$). This phase difference accompanied higher
Helpfulness ratings during Technique (estimated difference $=0.17$, 95\% CI
[0.06, 0.28], $d=0.22$, $p=.003$), whereas Judgement Trust was slightly higher
during Challenge ($0.11$, [0.00, 0.23], $d=0.12$, $p=.047$;
Figure~\ref{fig:combined-results}b--d). Neither Contact
nor Guidance Basis showed a significant main effect in the models.

Prior personal-training experience was related differently to participants'
ratings and their movement performance (Figure~\ref{fig:combined-results}e--g).
Those without this experience reported higher Comfort (estimated difference
$=0.36$, 95\% CI [0.06, 0.66], $d=0.56$, $p=.02$) and Helpfulness
($0.35$, [0.04, 0.67], $d=0.46$, $p=.03$). At the same
time, participants who had worked with a personal trainer received Movement
Quality scores an estimated 0.39 points higher (95\% CI [0.11, 0.68],
$d=0.53$, $p=.009$).

The relationship between Contact and Judgement Trust also varied across the
exercises. Contact interacted with Trunk Constraint ($p=.009$; Holm-adjusted
$p=.04$). Specifically, participants receiving Contact reported higher
trust in More Constrained than Less Constrained exercises (0.25, 95\% CI [0.03,
0.47], $d=0.26$, $p=.03$). The corresponding difference under No Contact was
not significant. Comparisons between Contact and No Contact within each
constraint level were also nonsignificant. Table~\ref{tab:exercise} shows
that this pattern came mainly from the seated shoulder press, which received
higher trust than the other three exercises under Contact (Holm-adjusted
$p<.01$ for each comparison).

Guidance Basis made a difference to how Helpfulness changed across training
phases (Guidance Basis $\times$ Training Phase, $p=.01$; Holm-adjusted
$p=.042$). Under Visual
Guidance, ratings declined from Technique to Challenge by 0.31 points
(95\% CI [0.15, 0.47], $d=0.41$, $p=.0001$). With Physiology Guidance, the estimated
decline was 0.03 points and was not significant ($p=.7$). The two guidance
conditions did not differ significantly within either phase.

\begin{table}[!htbp]
\centering
\caption{Significant comparisons for discrete independent variables.}
\label{tab:selected-posthoc}
\fontsize{7.8}{9.2}\selectfont
\setlength{\tabcolsep}{3pt}
\renewcommand{\arraystretch}{1.10}
\begin{tabular}{@{}>{\raggedright\arraybackslash}p{.10\textwidth}
>{\raggedright\arraybackslash}p{.15\textwidth}
>{\raggedright\arraybackslash}p{.14\textwidth}
>{\raggedright\arraybackslash}p{.14\textwidth}
>{\raggedright\arraybackslash}p{.16\textwidth}
r l r@{}}
\toprule
\textbf{DV} & \textbf{IV} & \textbf{IV Level} & \textbf{IV Level compared to} &
\textbf{Estimation (95\% CI)} & $d$ & \textbf{$t$ value} & \textbf{\textit{p}} \\
\midrule
Comfort & Coaching Experience & No & Yes & $0.36$ [0.06, 0.66] & 0.56 & $t(42)=2.44$ & .02 \\
\midrule
\multirow{3}{=}{Helpfulness} & Training Phase & Technique & Challenge & $0.17$ [0.06, 0.28] & 0.22 & $t(237)=3.03$ & .003 \\
 & Coaching Experience & No & Yes & $0.35$ [0.04, 0.67] & 0.46 & $t(42)=2.27$ & .03 \\
 & Guidance Basis $\times$ Training Phase & Visual $\times$ Technique & Visual $\times$ Challenge & $0.31$ [0.15, 0.47] & 0.41 & $t(237)=3.89$ & .0001 \\
\midrule
\multirow{2}{=}{Judgement Trust} & Training Phase & Challenge & Technique & $0.11$ [0.00, 0.23] & 0.12 & $t(237)=2.00$ & .047 \\
 & Contact $\times$ Trunk Constraint & Contact $\times$ More Constrained & Contact $\times$ Less Constrained & $0.25$ [0.03, 0.47] & 0.26 & $t(46)=2.30$ & .03 \\
\midrule
\multirow{3}{=}{Movement Quality} & Trunk Constraint & More Constrained & Less Constrained & $0.48$ [0.32, 0.63] & 0.64 & $t(46)=6.32$ & $<$.0001 \\
 & Training Phase & Technique & Challenge & $0.13$ [0.02, 0.24] & 0.18 & $t(237)=2.37$ & .02 \\
 & Coaching Experience & Yes & No & $0.39$ [0.11, 0.68] & 0.53 & $t(42)=2.76$ & .009 \\
\bottomrule
\end{tabular}
\vspace{2pt}
\parbox{\textwidth}{\footnotesize Notes: Estimates subtract ``IV Level compared to''
from ``IV Level.'' Visual denotes Visual Guidance. Simple effects were
examined for interactions that remained significant after Holm correction;
the table lists comparisons with $p<.05$.}
\end{table}

\begin{table}[!htbp]
\centering
\caption{Estimated ratings by exercise and contact condition.}
\label{tab:exercise}
\fontsize{8.0}{9.6}\selectfont
\setlength{\tabcolsep}{4pt}
\begin{tabular}{@{}l l c c c r@{}}
\toprule
\textbf{DV} & \textbf{Exercise} & \textbf{No Contact} & \textbf{Contact} & \textbf{Contact $-$ No Contact (95\% CI)} & \textit{p} \\
\midrule
\multirow{4}{*}{Comfort} & A1 reverse fly & 4.09 & 4.22 & $0.13$ [$-0.20$, 0.46] & .4 \\
 & A2 shoulder press & 4.20 & 4.30 & $0.11$ [$-0.22$, 0.44] & .5 \\
 & B1 rear-delt row & 4.30 & 4.28 & $-0.02$ [$-0.35$, 0.31] & .9 \\
 & B2 curl & 4.26 & 4.24 & $-0.02$ [$-0.35$, 0.31] & .9 \\
\midrule
\multirow{4}{*}{Helpfulness} & A1 reverse fly & 4.01 & 4.14 & $0.13$ [$-0.25$, 0.50] & .5 \\
 & A2 shoulder press & 4.07 & 4.26 & $0.19$ [$-0.19$, 0.57] & .3 \\
 & B1 rear-delt row & 4.05 & 4.18 & $0.12$ [$-0.25$, 0.50] & .5 \\
 & B2 curl & 4.05 & 4.10 & $0.04$ [$-0.33$, 0.42] & .8 \\
\midrule
\multirow{4}{*}{Judgement Trust} & A1 reverse fly & 3.84 & 3.57 & $-0.27$ [$-0.78$, 0.24] & .3 \\
 & A2 shoulder press & 3.80 & 4.05 & $0.25$ [$-0.26$, 0.76] & .3 \\
 & B1 rear-delt row & 4.00 & 3.54 & $-0.46$ [$-0.97$, 0.05] & .08 \\
 & B2 curl & 3.71 & 3.57 & $-0.15$ [$-0.66$, 0.37] & .6 \\
\midrule
\multirow{4}{*}{Movement Quality} & A1 reverse fly & 2.81 & 2.73 & $-0.08$ [$-0.44$, 0.29] & .7 \\
 & A2 shoulder press & 3.02 & 2.67 & $-0.34$ [$-0.70$, 0.02] & .06 \\
 & B1 rear-delt row & 2.47 & 2.38 & $-0.10$ [$-0.46$, 0.26] & .6 \\
 & B2 curl & 3.41 & 3.19 & $-0.22$ [$-0.58$, 0.14] & .2 \\
\bottomrule
\end{tabular}
\vspace{2pt}
\parbox{\textwidth}{\footnotesize Notes: Estimates come from the models in
Table~\ref{tab:statistical-results} with Exercise in place of Movement
Visibility and Trunk Constraint.}
\end{table}

\subsection{Qualitative Results}
\label{sec:qual-results}

The interviews identified three themes: contact as a movement reference,
concerns about robot movement and contact, and expectations of robot coaching. The accounts below distinguish experienced interactions
from comparisons and expectations about future coaching.

\subsubsection{Contact as a Movement Reference}

Participants most frequently described contact as a way to check their
movement against a concrete endpoint. Eighteen
participants assigned Contact described the robot's hand as a reference for
movement range, height, or angle. CP05 explained that, when unsure how far to
move, the hand indicated, ``I can stop here.''
CP11 recalled positional limits during shoulder presses and reverse flies
that helped reduce unnecessary movement. Others described reaching the hand
as confirming that a repetition had reached the requested position. The hand made the instruction
concrete: participants could identify a particular height or location and
check whether their own body had reached it.

Participants also explained why they preferred a reachable reference to
watching a demonstration. When comparing the robot with a screen-based coach,
CP05 said, ``I only have to care about my body; as long as I can reach here,
I'm OK.'' CP05 anticipated that looking at a mirror could divert attention
and require a change in head position. The comparison
expressed why CP05 preferred the physical reference.

However, the purpose of a touch was not always clear. CP07 wanted accompanying
speech because, if the robot ``just puts its hand there, you need a moment to
figure out what it means.'' The suggested instructions specified whether to
raise the arm further or move it left or right. CP11 identified a different
limit when discussing muscle-site cues: the touch could indicate the shoulder
but did not clearly distinguish its anterior and posterior regions. In CP11's
words, it could ``only broadly indicate a region, without precisely identifying
a particular muscle.'' Thus, a location to reach could clarify movement range,
while a touch on the body could leave the intended adjustment or muscle unclear.

\subsubsection{Concerns About Robot Movement and Contact}

Participants' concerns about the robot's body extended beyond deliberate
touch. Eight participants described its motion, mass, or unpredictability as
a concern about being close to the robot; five were assigned No Contact. NV11 recalled that the robot
``kept moving around,'' which was frightening in the small room. CV11
described it as ``a heavy object with a lot of inertia'' and worried that it
might lean toward them. These accounts concerned the surrounding moving body,
even when the robot was not using contact to guide an exercise.

Participants also worried about what the robot could observe from its position. CP05 worried that
``the side you can see gets corrected, but the other side might be wrong.''
CV08 described a related difficulty when switching arms during a single-arm
dumbbell exercise: the robot provided a range cue on the right, but CV08 did not receive
comparable help after switching to the left. At that point, the assistance
felt like ``just having someone standing nearby watching me.'' Three
participants described having to avoid, protect, or otherwise account for
the robot while exercising. CP04 said, ``I
have to keep an eye on whether I'll bump into it.'' Another participant worried
that reaching its outstretched hand might topple it, while a No Contact
participant recalled accidentally walking into it as the most memorable
event.

The same participant could describe both benefits and difficulties with
contact. CP08 described contact as protective, but said that ``excessive
physical contact makes my movement go out of line.'' During a reverse fly,
the robot's hand initially marked the highest point of the movement. CP08
recalled that the robot then stepped closer, its arm pushed against their
body, and they moved sideways, restricting their left-arm movement.
The problem arose as the robot approached, although its original hand
position had provided a useful reference.

The usefulness of contact could also change during practice. CP06 said that
contact was needed while learning, but could interrupt once they became
familiar with the movement and performed it more quickly. CV11 described a
brief interruption on noticing contact, followed by a quick adjustment after
understanding it as guidance toward the intended rhythm. These accounts
showed that participants could value contact while also describing moments
when it required an adjustment or briefly interrupted their movement.

\subsubsection{Expectations of Robot Coaching}

Participants valued some humanlike functions while preferring other aspects
of the robot's nonhuman identity. Seven described its genderless status as
reducing an interpersonal barrier to guidance or touch. CP05 explained that
the robot was ``genderless in my eyes'' and, within acceptable body regions,
``it can touch me directly, and I will not feel any psychological barrier.''
CV09 similarly associated less resistance to guidance with the absence of a
human trainer's gendered identity. These accounts retained body-site
boundaries while assigning less interpersonal meaning to contact.

Fifteen participants compared robot coaching with the embarrassment,
evaluation, or pressure they associated with a human trainer. CV05 said that
the robot ``only attends to my exercise movements,'' whereas a human trainer
might ``scrutinize my appearance or body.'' NV10 valued that it would ``not
judge me as a beginner'' or scold them. Participants also mentioned patience,
the absence of a sales motive, and freedom from reciprocal emotional labor.

Physiological information was valued for its potential to inform a specific
training decision. Across conditions, participants discussed changes to
repetitions, intensity, stopping, or longer-term planning. NP07 described its
value as knowing ``how many sets I need and how much my body can handle
today.'' NP12 wanted sleep, HRV, and exercise HR to inform a daily
plan. NP09 preferred a concise instruction to repeated explanation of the
signal: the coach could simply say ``do a few more'' or ``you can stop now.''
These accounts located the expected benefit of personalization in using
information about an otherwise hidden bodily state to decide the next action.
NP12's request extended this expectation beyond the experimental session
to differences in readiness and recovery across days.

At the same time, seven participants described missing atmosphere,
responsive emotion, or skin-to-skin contact. CP08 said that the robot's
language and touch ``cannot compare with a real person.'' Participants therefore evaluated the robot's demonstrations, conversation,
personalized advice, and physical contact differently. A participant could appreciate the
robot's lack of interpersonal judgement while still wanting a more responsive
interaction. Preferences for humanlike coaching therefore depended on the
function under discussion.

\section{Discussion}

Neither contact nor access to HR information produced overall differences
in ratings or Movement Quality (RQ1); under Contact, however, Judgement Trust
was highest for the seated shoulder press, and Helpfulness declined less across
phases under Physiology Guidance. Novices used the robot's hand as a
movement endpoint, although a touch on the body could leave the intended
adjustment unclear (RQ2). They expected physiological information to
inform training decisions and valued corrections without interpersonal
evaluation (RQ3). The following discussion considers how these findings
inform humanoid coach design.

\subsection{Designing Humanoid Guidance for Different Exercises}

Designing a humanoid coach requires considering how its guidance fits the
exercise being performed. In our study, the relationship between Contact
and Judgement Trust differed across exercises. Under Contact, participants
reported the greatest trust for the seated shoulder press, which combined
limited visibility with more constrained trunk motion. These findings suggest
evaluating a humanoid's physical guidance in relation
to what the trainee can see and which body movements they must coordinate
while following the robot.

The interviews clarify how participants used the guidance. CP11 recalled
positional limits during shoulder presses and reverse flies, while CP05
described using the robot's hand to determine where a movement should stop.
When comparing the robot with a screen-based coach, CP05 also explained that
reaching the hand could allow them to concentrate on their own body. These
accounts complement research on augmented feedback \citep{sigrist2013feedback}
and robot position, pose, and hand-contact feedback \citep{mohan2024feedback}.
They suggest that a physical endpoint can be useful when novices are unsure
how far to move. Together with the exercise-dependent trust ratings, they
suggest considering the movement information a novice needs when choosing
how the robot explains and demonstrates an exercise.

More constrained exercises also received higher Movement Quality scores.
Research on resistance exercise shows that posture and exercise configuration
change trunk stabilization demands \citep{saeterbakken2012core,saeterbakken2013body}.
Professional teaching guidance also describes supported positions as a way to
simplify movements for novices by limiting trunk demands and degrees of
freedom \citep{lincoln2023progressive}.
Motor-learning research describes how learners can initially restrict joint
degrees of freedom when coordinating an unfamiliar action
\citep{vereijken1992freezing}. Constraining trunk motion may similarly reduce
the movements a novice needs to control while attending to an instruction.
For humanoid coaches, these demands provide context for interpreting both
the trainee's performance and their evaluation of the guidance. Our results
concern immediate performance; future work can examine how guidance across
different exercises supports learning and retention.

Prior coaching experience revealed another distinction. Participants who had
worked with a human trainer performed the exercises better, whereas those
without this experience rated the robot's comfort and helpfulness more
favorably.
Previous coaching may provide movement knowledge and a
different standard for evaluating guidance. A home robot-coaching study
likewise found fewer exercise errors without a significant difference in
perceived helpfulness \citep{salomons2022colocated}, and exercise participants'
preferred robot feedback style did not always yield their best performance
\citep{kaushik2025feedbackstyle}. Together, these findings
support evaluating how users experience the coaching alongside how they
perform the exercise.

\subsection{Making the Meaning of Physical Guidance Clear}

Contact served several instructional purposes, and participants did not find
each one equally clear. A reachable hand gave novices a concrete endpoint
against which to check their movement. However, CP07 wanted speech to specify
whether a touch meant raising the arm further or shifting its position.
CP11's account identifies a related difficulty with muscle-site cues: a touch
could indicate the shoulder without identifying the particular muscle to
engage. For a humanoid coach, indicating a location and explaining the action
to take at that location are distinct parts of guidance.

Human instructors similarly combine touch and talk when guiding movement
\citep{keel2023touch,ryou2025pedagogical}, and studies of robot touch show that
its stated purpose and preceding cues affect interpretation
\citep{chen2014touch,zhao2026pretouch}. Our findings suggest pairing a physical
cue with a short explanation suited to its purpose: whether the hand marks
an endpoint, requests a change in position, or identifies a body region.
This lets the robot connect a concrete reference with the movement the
trainee is being asked to perform.

Participants also considered how the robot moved near them. CP08 valued a
hand reference during a reverse fly but described being displaced when the
robot subsequently approached. CP06 anticipated interruptions when moving
faster, while CV11 described quickly adjusting after noticing contact.
Concerns extended beyond deliberate touch: five of the eight participants
describing concerns about motion, mass, or unpredictability were assigned
No Contact. Others worried about bumping into the robot or pulling it off
balance. These accounts connect robot proxemics and perceived safety
\citep{mumm2011proxemics,kulic2007physiological,akalin2022safety} to the
experience of following guidance while controlling a weight.

\subsection{Turning Physiological Information Into Training Advice}

Helpfulness declined more from Technique to Challenge under Visual Guidance
than under Physiology Guidance, although the guidance conditions did not
differ significantly within either phase. The interviews give this pattern
a practical context: participants valued physiological information for the
training decisions it could inform. They discussed repetitions, exercise
intensity, stopping, and longer-term planning. NP09 preferred a short
instruction such as continuing or stopping to repeated explanations of the
signal, while NP12 wanted future guidance to consider sleep and recovery.

For a humanoid coach, physiological information becomes useful to the trainee
when it supports an understandable training decision. Human-coaching research
shows how tracked data are interpreted alongside knowledge of the person and
situation \citep{rutjes2019beyond,rutjes2022data}; our WoZ setup used an expert
to supply this judgement. Participants' accounts point to what a future
autonomous coach should communicate: whether to continue, pause, or adjust
training, with an explanation suited to the trainee's interest. HR is one
source of information for these decisions \citep{achten2003heartrate};
requests for readiness and recovery information show that expectations can
extend beyond the current set. The design implication is to connect a
reading to a clear next action and explain its relevance when the trainee
needs that explanation. Moreover, given the development of remote physiological measurement \citep{wang2025physmle,wang2025physdrive},
future humanoid coaches could combine physiological information
with movement observations in a less invasive way, to adapt physical guidance and
training advice across exercises and training phases.

\subsection{What Novices Want From a Robot Coach}

Participants wanted a coach that could demonstrate, correct, and respond to
their condition, while also appreciating qualities they attributed to its
nonhuman identity. Fifteen associated robot coaching with less embarrassment,
evaluation, or pressure than human coaching. Seven described the robot as
genderless, which reduced an interpersonal barrier to touch or correction.
These accounts are relevant to evaluation concerns in weight training
\citep{salvatore2010gym} and the social meanings of gender cues in HRI
\citep{perugia2023gendering}. These comparisons were collected before participants were told that a human
trainer had controlled the robot.

At the same time, some participants missed the warmth, atmosphere, and
responsive emotion of a human trainer. Their preferences therefore depended
on the aspect of coaching: they could welcome demonstrations and personalized
advice while preferring less concern about how another person viewed their
appearance or ability. Humanoid coaches can respond to these preferences
through specific corrections, patient explanations, and encouragement that
does not embarrass the trainee. Designing humanoid coaching therefore involves both coordinating the robot's
physical actions with an exercise and shaping how its corrections are
socially received.

\section{Limitations}

First, the study included 48 novices, with 12 participants per condition, and may
have missed smaller effects. The quantitative analyses are exploratory,
given comparisons across several outcomes. Each
visibility--constraint combination contained one exercise, so these
attributes remain tied to the selected movements. Technique always preceded
Challenge, combining increased load with practice, order, and fatigue.

Besides, one professional trainer operated one \unitree{} during a single session.
The findings may vary with the trainer, robot, and users' familiarity
\citep{leite2013longterm}. The trainer used professional judgement to interpret
HR and adjust guidance, without a fixed mapping from HR to instructions or
a separate record of each HR-informed decision. Our findings describe
novices' responses to robot guidance produced through this WoZ implementation.
Implementing autonomous coaching will require integrating perception and
coaching decisions that were supplied by the trainer here. HR also provides
only a partial account of exercise demand
\citep{achten2003heartrate}.

Finally, interviews were retrospective, four
participants did not take part, and condition-specific probes may have shaped
recall. Accounts comparing human and robot coaches express participants'
perceptions; the experiment included no human-coach condition. Knowing that
a human was operating the robot may also change those perceptions. Participants
were also young novices interacting in Mandarin. Further work can
examine how the findings extend to other populations and repeated training.

\section{Conclusion}

We investigated humanoid robot coaching through a WoZ study with 48
resistance-training novices, varying physical contact and the availability
of HR information for coaching. Trust under Contact varied across exercises and
was highest for the seated shoulder press, while Helpfulness declined less across
training phases under Physiology Guidance than Visual Guidance.
Interviews revealed how participants used the
robot's hand as a movement reference and why some touches needed further
explanation. Participants expected physiological information to inform
training decisions and associated robot coaching with less interpersonal
judgement than human coaching, while some missed human warmth and
responsiveness. Together, the findings identify qualities novices seek in a
humanoid coach: physical guidance they can interpret, advice relevant to
their condition, and corrections they feel comfortable receiving. These
qualities inform the design of humanoid coaches that support novices
across different resistance exercises.

\section*{Acknowledgement}

The authors based in Quebec, Canada gratefully acknowledge financial support
from the Natural Sciences and Engineering Research Council of Canada (NSERC)
Discovery Grant program, the Fonds de recherche du Qu\'{e}bec AUDACE
International Program (FRQ AUDACE International), the Canada Research
Coordination Committee's New Frontiers in Research Fund Exploration stream
(CRCC NFRF Exploration), and the Canada Foundation for Innovation John R.
Evans Leaders Fund (CFI-JELF). This work was also supported by the Guangdong
Provincial Key Lab of Integrated Communication, Sensing and Computation for
Ubiquitous Internet of Things (No. 2023B1212010007). This project was
undertaken thanks to funding from IVADO and the Canada First Research
Excellence Fund.

\FloatBarrier
\bibliographystyle{apacite}
\bibliography{references}

\clearpage
\appendix

\section{Robustness Analyses}
\label{app:sensitivity}

We examined the core interactions under four additional specifications:
a participant random intercept only; a full design model with all interactions
of Contact and Guidance Basis with Movement Visibility, Trunk Constraint, and
Training Phase; the primary model with Robot Experience, the three NARS
subscales, Touch Aversion, and Trust Propensity as additional covariates; and
cumulative link mixed models with the primary fixed and random effects. All analyses used the 384 episodes from 48 participants.
Table~\ref{tab:sensitivity} reports the core interaction estimates.

The estimates were unchanged across the linear specifications. The cumulative link
models gave the same pattern, although the Training Phase effect on Judgement
Trust was not significant ($p=.2$). Replacing
Movement Visibility and Trunk Constraint with Exercise gave a Contact $\times$
Exercise interaction for Judgement Trust ($p=.01$).

\begin{table}[t]
\centering
\small
\caption{Core interaction estimates across model specifications. Each cell
reports a difference in differences on the original five-point scale,
[95\% CI], and $p$. The trust contrasts compare Contact with No Contact for
More Constrained minus Less Constrained trunk movement and Limited minus
More Accessible visibility. The Guidance Basis contrasts compare Physiology
with Visual Guidance for Challenge minus Technique.}
\label{tab:sensitivity}
\setlength{\tabcolsep}{3pt}
\begin{tabular}{@{}>{\raggedright\arraybackslash}p{.22\linewidth}>{\raggedright\arraybackslash}p{.18\linewidth}>{\raggedright\arraybackslash}p{.18\linewidth}>{\raggedright\arraybackslash}p{.18\linewidth}>{\raggedright\arraybackslash}p{.18\linewidth}@{}}
\toprule
Specification & Contact $\times$ Trunk Constraint (Judgement Trust) & Contact $\times$ Visibility (Judgement Trust) & Guidance Basis $\times$ Phase (Helpfulness) & Guidance Basis $\times$ Phase (Movement Quality) \\
\midrule
Primary model & .42 [.11, .73]\newline $p=.009$ & .29 [$-.02$, .61]\newline $p=.07$ & .28 [.06, .50]\newline $p=.01$ & .22 [.00, .43]\newline $p=.047$ \\[3pt]
Random intercept only & .42 [.17, .67]\newline $p=.001$ & .29 [.04, .54]\newline $p=.02$ & .28 [.04, .52]\newline $p=.02$ & .22 [$-.02$, .46]\newline $p=.08$ \\[3pt]
Full design model & .42 [.10, .73]\newline $p=.01$ & .29 [$-.02$, .61]\newline $p=.07$ & .28 [.06, .50]\newline $p=.01$ & .22 [.00, .44]\newline $p=.048$ \\[3pt]
Additional covariates & .42 [.11, .73]\newline $p=.009$ & .29 [$-.02$, .61]\newline $p=.07$ & .28 [.06, .50]\newline $p=.01$ & .22 [.00, .43]\newline $p=.047$ \\[3pt]
Cumulative link model & $p=.005$ & $p=.08$ & $p=.02$ & $p=.04$ \\
\bottomrule
\end{tabular}
\end{table}

\section{Post-Session Scales}
\label{app:post}

After the final episode, participants completed the 12-item Trust in
Automation scale ($\alpha=.856$; \citealp{jian2000trust}) and the five-item
Godspeed perceived intelligence scale ($\alpha=.876$;
\citealp{bartneck2009godspeed}). Linear models with Contact, Guidance
Basis, their interaction, Coaching Experience, and gender showed no significant
effect of the coaching conditions (Table~\ref{tab:post}). Participants
with coaching experience rated the robot's perceived intelligence lower
($p=.03$).

\begin{table}[t]
\centering
\small
\caption{Post-session scale scores by condition, $M$ ($SD$), and $p$ values of
the condition effects.}
\label{tab:post}
\footnotesize
\setlength{\tabcolsep}{3pt}
\begin{tabular}{@{}l cccc ccc@{}}
\toprule
Scale & NV & NP & CV & CP & Contact & Guidance Basis & Interaction \\
\midrule
Trust in Automation & 3.78 (0.62) & 3.49 (0.65) & 3.80 (0.60) & 3.78 (0.31) & .3 & .5 & .4 \\
Perceived Intelligence & 3.82 (0.67) & 3.43 (0.68) & 3.85 (0.85) & 3.63 (0.60) & .5 & .3 & .7 \\
\bottomrule
\end{tabular}
\end{table}

\section{ECG Processing}
\label{sec:ecg-processing}

The Android program received 16-bit ECG samples over Bluetooth at 500 Hz and
assigned 2-ms monotonic timestamps. R-peak detection used squared consecutive
sample differences, with a threshold of 35\% of the preceding 0.5-s maximum
plus one and a 200-ms refractory period. RR intervals outside 200--2,000 ms
were discarded. An interval differing by more than 20\% from the median of
the five latest valid intervals was rejected; after three consecutive
rejections, the next interval within range was accepted. HR was
calculated as $60{,}000/RR$ (RR in milliseconds) and constrained to 30--240 bpm.
Exponentially weighted moving averages used $\alpha=.25$ for the current
display and $\alpha=.12$ for zone classification. Empty lead-off frames were
excluded. Only Physiology Guidance made the heart-rate and individualized-zone
display available to the trainer.

\section{Interview Outline}
\label{app:interviewguide}

Table~\ref{tab:interviewguide} presents an English translation of the Mandarin
semi-structured interview outline. The guide recommended approximately
10 minutes and included separate wording for contact and nearby guidance
without contact. Follow-up questions could vary with participants' answers.

\begin{table}[!ht]
  \caption{Outline of the post-session semi-structured interview (English
  translation of the Mandarin guide).}
  \label{tab:interviewguide}
  \footnotesize
  \setlength{\tabcolsep}{3pt}
  \renewcommand{\arraystretch}{1.08}
  \begin{tabularx}{\textwidth}{@{}p{0.17\textwidth}p{0.035\textwidth}X@{}}
    \toprule
    Type & No. & Questions and probes \\
    \midrule
    Memorable experience
      & 1
      & Looking back on the training session, which moments or robot
        behaviors stood out most to you? \\
    \addlinespace[2pt]
    Robot's role
      & 2
      & How did you understand the robot's role during the training?
        Which specific behaviors led you to that understanding? \newline
        \textit{Probes:} Was it more like supervising, correcting,
        protecting, accompanying you, or carrying out the training routine?
        Did its role change between the Technique and Challenge
        phases? Did you feel that it understood you, or that it was simply
        following a fixed program? \\
    \addlinespace[2pt]
    Intervention timing
      & 3
      & How would you evaluate when the robot chose to intervene or not
        intervene? Was any intervention too early, too late, or unnecessary,
        or was there a time when it should have intervened but did not? \\
    \addlinespace[2pt]
    Effects of intervention
      & 4
      & Recall a robot intervention that you considered the most effective
        or ineffective. After it intervened, what changed in your movement,
        pace, attention, or the way you continued training? \\
    \addlinespace[2pt]
    Contact / proximity
      & 5
      & \textit{With contact:} When the robot guided you through physical
        contact, how did that contact affect your understanding of the cues,
        adjustments to your movements, and continuation of training? \newline
        \textit{Without contact:} When the robot guided you near your body
        without touching you, how did that approach affect your
        understanding of the cues, adjustments to your movements, and
        continuation of training? \\
    \addlinespace[2pt]
    Exercise differences
      & 6
      & Of the four exercises, in which did you think the robot could best
        judge whether you needed help, and in which was this hardest?
        Why? \\
    \addlinespace[2pt]
    Control and adaptation
      & 7
      & Which aspects of the robot's coaching should users configure
        themselves, and which could the robot gradually adjust as they
        use it? \\
    \addlinespace[2pt]
    Human coach
      & 8
      & Compared with a human fitness coach, which practices should the
        robot retain, and which should it handle differently? \\
    \addlinespace[2pt]
    Virtual coach
      & 9
      & Compared with a virtual coach, which practices should the robot
        retain, and which should it handle differently? \\
    \addlinespace[2pt]
    Priority improvement
      & 10
      & If you could change only one aspect of this humanoid fitness coach,
        what would you most want to change? \\
    \bottomrule
  \end{tabularx}
\end{table}

\FloatBarrier
\end{document}